\documentclass{iopart}
\newcommand{\orcid}[1]{}
\newcommand{\affil}[1]{\address{#1}}
\newcommand{\email}[1]{\ead{#1}}

\usepackage{silence}
\usepackage{anyfontsize}

\usepackage[numbers]{natbib}
\usepackage{subcaption}

\usepackage{xcolor} 
\usepackage{rotating}

\usepackage{lipsum}
\usepackage{upgreek}
\usepackage{amssymb}

\usepackage{enumitem}

\begin{document}

\title{A Concept for the LILA Observatory GW Detector}

\author{Volker Quetschke$^{1,*}$\orcid{0000-0002-8012-4868}, Teviet Creighton$^1$\orcid{0009-0006-8610-1399}, Philippe Lognonn\'e$^2$\orcid{0000-0002-1014-920X}, Mark P. Panning$^3$\orcid{0000-0002-2041-3190}, Brett N. Shapiro$^{4}$\orcid{0000-0002-0216-9534}, Phoenix M. Harris$^5$\orcid{0009-0002-5907-0030}, James Trippe$^5$\orcid{0000-0003-1525-6300}, Anjali B. Yelikar$^5$\orcid{0000-0002-8065-1174}, and Karan Jani$^5$\orcid{0000-0003-1007-8912}}

\affil{$^1$South Texas Space Science Institute, University of Texas Rio Grande Valley, Brownsville, TX, USA}

\affil{$^2$Université Paris Cité, Institut de Physique du Globe de Paris, CNRS, Paris, France}

\affil{$^3$Jet Propulsion Laboratory, California Institute of Technology, Pasadena, CA, USA}

\affil{$^4$Space Exploration Sector, The Johns Hopkins Applied Physics Laboratory, Laurel, MD, USA}

\affil{$^5$Vanderbilt Lunar Labs Initiative, Vanderbilt University, Nashville, TN, USA}

\affil{$^*$Author to whom any correspondence should be addressed.}

\email{volker.quetschke@utrgv.edu}

\date{\today}

\begin{abstract}
  This paper presents a concept and astrophysical reach for the Lunar Interferometer Laser Antenna (LILA) Observatory gravitational wave (GW) detector. Applying projected, but plausible noise limitations, we present a strain sensitivity to detect astrophysical gravitational waves in the frequency range from millihertz to kilohertz. The LILA Observatory is an interferometric gravitational wave detector with 40-km-long arms that combines two different, but related methods to measure gravitational waves. It uses two interferometric systems sharing the same space envelope. First, to measure the ground motions of the Moon that, when excited by GWs, are making the Moon a resonant amplifier at low frequencies and secondly a seismically isolated, suspended interferometer that directly measures the strain induced by GWs.
  
  The detector concept leverages the quiet seismic environment of the Moon and the lower gravity to reduce the corner frequencies of suspended optics.
  We show that this LILA Observatory concept achieves the GW sensitivity required to study astrophysical sources throughout this range.
\end{abstract}


\section{Introduction}
\label{s:introduction}

The Earth's Moon provides a quiet seismic environment, a natural hard vacuum and has only $1/6$ of Earth's gravity that can be leveraged to create a GW detector with a wide-ranging sensitivity. The LILA Observatory concept combines detection schemes that treat the Moon as a mechanical resonant GW antenna~\cite{Harms:2021,Creighton:2025,Majstorovic:2025,Katsanevas:2020}, and fully-suspended interferometric detectors like Terrestrial GW observatories such as Advanced LIGO~\cite{ligo2015advanced}, Advanced Virgo~\cite{VIRGO:2014yos} and the future next generation detectors Cosmic Explorer~\cite{evans2021horizon,reitze2019cosmic,srivastava2022science} and Einstein Telescope~\cite{punturo2010einstein,maggiore2020science,hild2011sensitivityET}. 

The proposed LILA~\cite{jani2021gravitational,Jani:2025} project complements other GW detectors by filling the mid-band gap that is left between the planned ESA-NASA mission LISA~\cite{LISA:1998,LISA:colpi2024} and the next generation Earth-based detectors Cosmic Explorer and Einstein Telescope. No currently planned space mission or terrestrial experiment can access this range.

Observing the continuous GW spectrum enables science that addresses the New Messengers
and New Physics objectives from the 2020 Decadal Survey~\cite{Astro2020} from the National Academies of Sciences, Engineering, and Medicine.  LILA Observatory opens a wider and deeper view into the Universe. Placing a GW detector on the Moon leverages some key advantages of the Lunar environment and is recommended in the Human Exploration Across the Moon 2026 study~\cite{NAS2026HumanExplorationMoon} from the National Academies of Sciences, Engineering, and Medicine.

The general layout of the LILA Observatory will be described in Section~\ref{sec:lila_obs} and the noise sources and the resulting sensitivity will be investigated in Section~\ref{sec:noise-sources}. The projected astrophysical reach based on the GW sensitivity limits discussed in this paper will be presented in Section~\ref{sec:astrophys}.

\section{The LILA Observatory}
\label{sec:lila_obs}

The LILA Observatory is a proposed long-baseline laser interferometric observatory deployed on the lunar surface. The baseline observatory consists of three stations arranged in an equilateral triangular configuration with side lengths of $40\,\mathrm{km}$. The three stations comprise a primary corner station and two remote end stations connected by laser links along the three sides of the triangle.

    

The observatory incorporates two complementary measurement systems: the \emph{Lunar Deformation Channel} (LDC) for the low frequency band and the \emph{Geodesic Displacement Channel} (GDC) for the higher frequency band. The LDC is designed to measure lunar surface deformation through optical components that are rigidly coupled to the lunar regolith, while the GDC employs suspended optical elements to provide sensitivity to geodesic displacement and inertial motion with reduced coupling to local ground disturbances. In addition, all three stations will be instrumented with highly sensitive three-axis seismometers that record ground motion beneath the stations to support seismic-noise subtraction on the GDC and LDC channels. 

The primary corner station contains the laser source, beam splitter, remaining optical components, and the associated control and readout electronics. The two end stations are designed to be considerably simpler, each containing a phase-coherent corner retroreflector that returns the incident laser beam to the transmitting station while maximizing optical return power and minimizing infrastructure requirements, see~\cite{MoonLIGHT:2023,muccino2025moonlight}.

The LDC design does not employ suspension systems. Instead, all optical components are mounted on monolithic optical benches that are rigidly anchored to the lunar bedrock. This arrangement provides direct sensitivity to tidal deformation, seismic activity, long-term crustal motion, and other geophysical processes. In contrast, the GDC employs suspended optical elements to realize precision measurements of relative inertial displacement and geodesic motion.  See sections~\ref{ssec:LDC} and \ref{ssec:GDC} below for further details on the optical layout and detector configuration for the LDC and GDC designs.

\begin{figure}[htbp]
\centering
\includegraphics[trim=7cm 6.5cm 4.9cm 1.0cm,clip,width=0.5\textwidth]{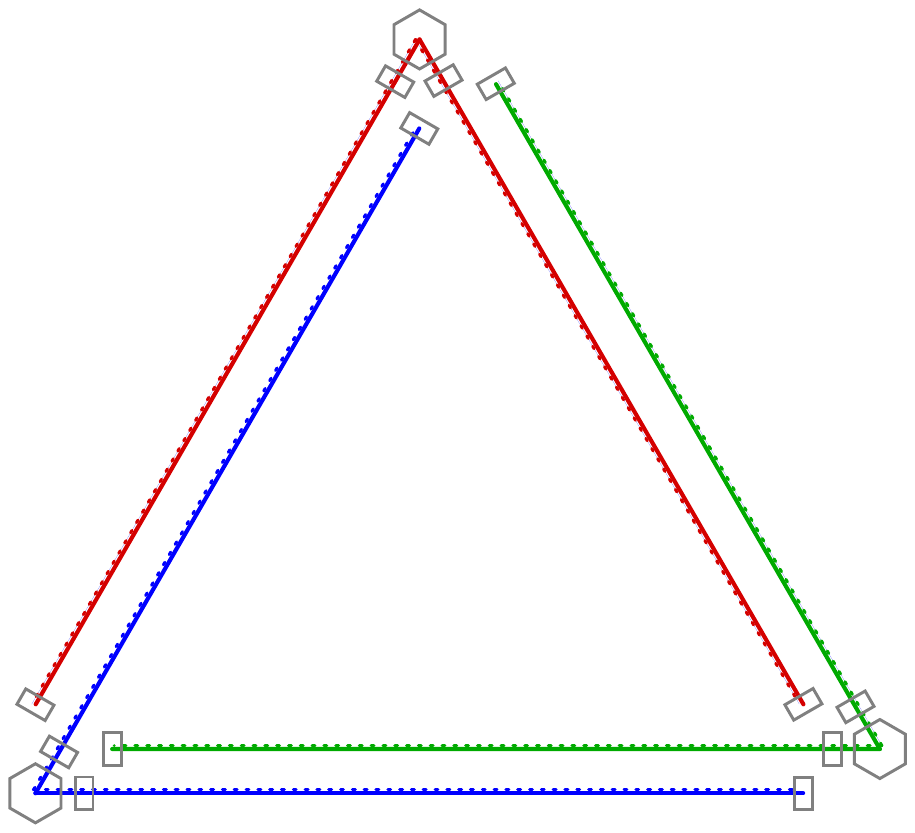}
\caption{Schematic layout of the assemblies that constitute the three separate detectors. The gray hexagons depict the corner assemblies. The gray rectangles adjacent to the corner assemblies represent the near assemblies, while the remaining gray rectangles represent the far assemblies located 40~km away.
Three sets of assemblies, shown in blue, green, and red, each form an independent GW detector. The LDC and GDC interferometers are located on top of each other, the dotted lines symbolize the LDC strainmeter beam path and the continuous lines symbolize the GDC beam path.}
\label{fig:lila_obs_on_moon}
\end{figure}

The three stations are operated as Michelson interferometers with an arm opening angle of $60^\circ$. Although an individual $60^\circ$ Michelson interferometer exhibits a modest reduction in strain sensitivity relative to a conventional $90^\circ$ geometry, the triangular topology provides a substantial architectural advantage.

The differential arm-length change induced by a plus-polarized gravitational wave is proportional to
\begin{equation}
  \label{eq:arm-angle}
  \Delta L \propto hL\sin\zeta
\end{equation}
leading to a scaling factor of $h \propto \frac{1}{\sin\zeta}$ where $\zeta$ is the angle between the arms. The angle $\zeta$ will be included when applicable in the noise estimates in Section~\ref{sec:noise-sources} below.

The three baselines can be combined pairwise to form three independent Michelson interferometers using the same physical footprint. Consequently, both the LDC and GDC can be implemented as networks of three interferometers sharing the same landing sites and the same space for the optical beams. This configuration provides three independent GW detectors, with LDC and GDC channels, improves noise discrimination, enables enhanced reconstruction of signal direction and polarization, and significantly increases the scientific return while requiring only three landing sites on the lunar surface. See Figure~\ref{fig:lila_obs_on_moon} for a schematic layout of the three detectors.

To ensure reliable operation in the lunar environment, all stations are equipped with sunshields and thermally insulated enclosures that are also actively temperature stabilized involving cooling and heating. The observatory is intended to operate near an actively stabilized operating temperature of approximately $300\,\mathrm{K}$, consistent with the average lunar ambient temperature. This approach minimizes thermal fluctuations while avoiding the additional complexity and resource demands associated with cooling systems for operation at cryogenic temperatures. In addition, short beam tubes containing optical baffles and electrostatic precipitators are incorporated to mitigate stray light and reduce contamination from lunar dust, see also~\cite{Harris2026LunarDust}. 

The resulting observatory combines long-baseline interferometry with efficient infrastructure utilization and complementary geodesic and inertial sensing capabilities, providing a unique platform for precision investigations of lunar deformation, seismic phenomena, and fundamental displacement measurements on unprecedented spatial scales.
By enabling three independent 40\,km-scale Michelson interferometers with  three deployment locations, LILA Observatory provides a versatile platform for gravitational-wave astronomy, lunar geophysics, and future precision measurements on the lunar surface.


In addition to making GW measurements the LDC part of the detector will enable precise insights into selenology. It is expected to measure lunar normal modes below 10 mHz with high signal-to-noise ratios for numerous moonquakes, enabling detailed seismic studies of the Moon's internal structure~\cite{Panning:2026}.
The three detectors acting as seismometers will constitute a local network, able to locate local sources of seismicity, such as impacts \cite{Lognonne+2009} and thermal moonquakes, in addition to deep moonquakes \cite{Lognonne+2015b}. 
Such measurements could enable significant advances in the understanding of both
the spherically symmetric and the 3D deep internal structure of the Moon, as well as the crustal structure below LILA.

\begin{figure}[thbp]
\centering
\resizebox{350pt}{!}{
\includegraphics{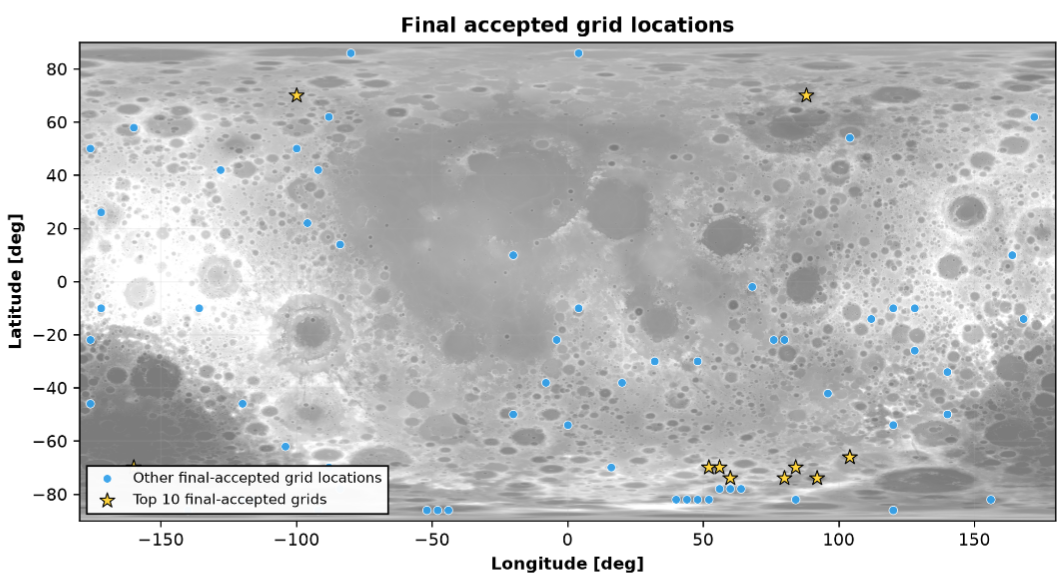}
}
\caption{\label{fig:Site}
   LILA Observatory (bottom) grid locations (blue circles), with the ten highest-ranked grid locations marked by yellow stars from site selection search in ~\cite{Trippe:2026}.
  }
\end{figure}

\subsection{Placement on the Moon's surface}

The full LILA Observatory, with equilateral arms of at least 40~km length and an angle of $60^\circ$ between the arms requires an unobstructed line of sight (LOS) between the endpoints of the triangle to allow for the operation of the three overlapping GW detectors. This requirement favors deployment of the three stations on the rim of a large crater, with each station maintaining a clear line of sight to the other two stations. Deployment is assumed to be performed with three separate spacecraft with precise landing, bypassing the need to deploy multi-tonne suspension systems via rover.  

The Moon’s changing orientation and orbital motion provide the time-dependent source modulation needed for sky localization, hence the detector response does not impose a location requirement for a specific lunar region. The LOS requirement and triangular geometry are the primary constraints on locating suitable deployment sites for the LILA Observatory. Lunar scarp and magnetic anomalies both threaten to introduce noise in the signal by coupling to the detector. Environmental threats, such as dust and radiation, increase engineering challenges. 

Trippe et al.~\cite{Trippe:2026} have conducted a search of existing lunar datasets and identified 71 locations for LILA Observatory placements. Hard criteria, where failure to meet the criteria resulted in rejection of the site, included checking line-of-sight, geometry, 50 km distance to scarp, and 50 km distance to magnetic anomalies checks. Candidate sites that satisfied the hard constraints were ranked according to latitude preference (a proxy for dust and radiation exposure), line-of-sight clearance margin, and distance from lunar scarps. Figure~\ref{fig:Site} shows the accepted sites in blue, with the top ten scorers marked with stars. Relaxation of the requirement of 0.1\% of the fractional side-length spread would lead to less perfect triangles, but would likely increase the number of suitable locations.

\begin{figure}[htbp]
\centering
\includegraphics[trim=4cm 0.5cm 4cm 0.5cm,clip,width=0.7\textwidth]{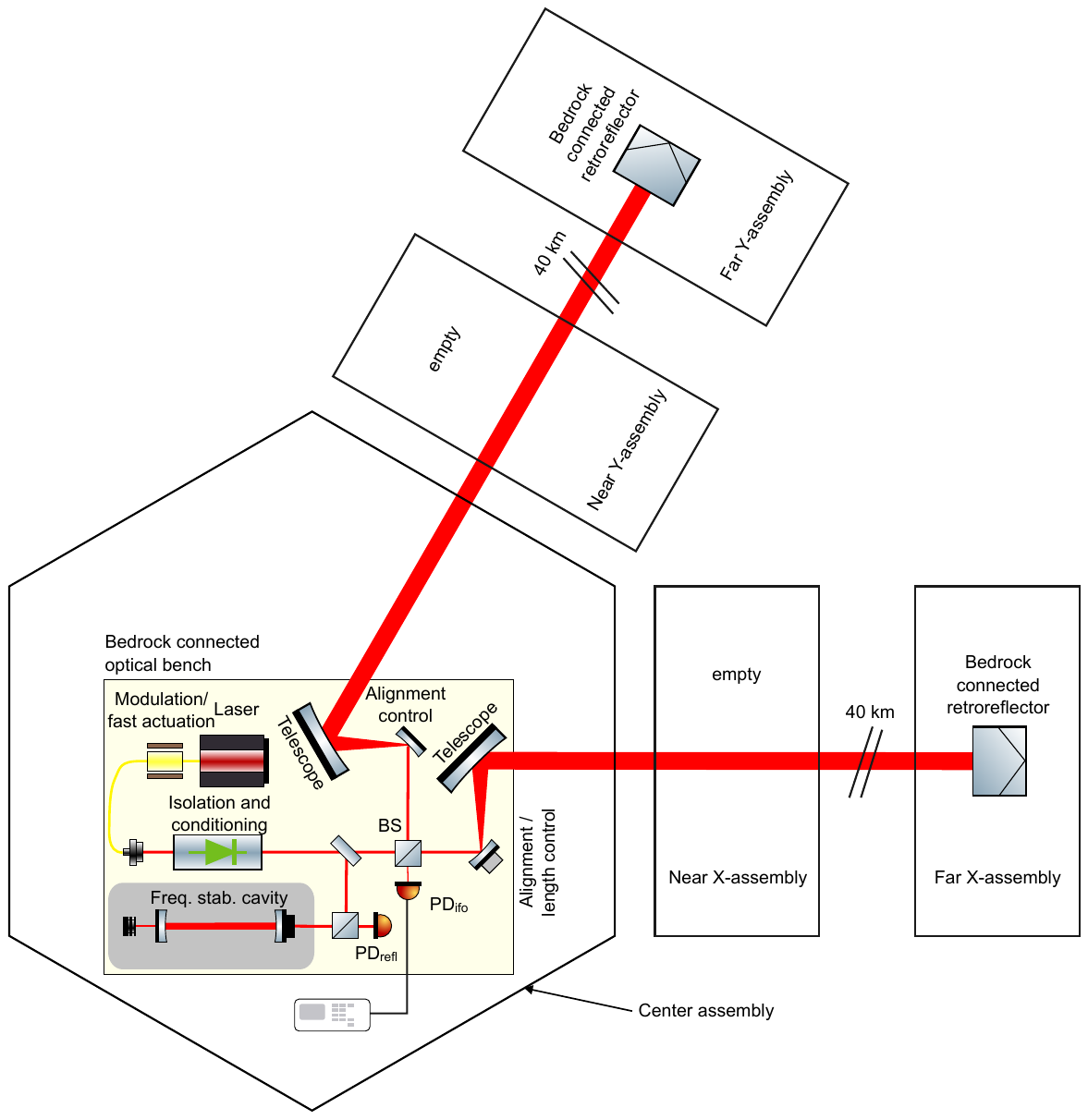}
\caption{Shows the optical layout of the LDC detector. The center assembly contains a quasi monolithic optical bench with a frequency and intensity stabilized 1064~nm 500~mW laser system and the optical elements of the near side of the interferometer. The laser beam is passing the beam splitter and then expanded with a telescope to the beam diameter that will traverse 40~km to the far assembly.
A retroreflector is located in the far assemblies. The state of the interferometer is read by a photodetector and recorded into a data acquisition system.}
\label{fig:LDC}
\end{figure}

\subsection{The LDC Detector}
\label{ssec:LDC}

Following the approach in~\cite{Harms:2022,Creighton:2025}, two mechanisms by which a gravitational wave may interact with a Lunar-based detector can be identified:
The \textit{inertial regime}, in which the Moon acts like a fluid body, and the \textit{mechanical regime}, in which the Moon behaves like an elastic oscillator \cite{Majstorovic:2025}.

The regimes are distinguished by the mechanical response of the Moon $QL_\mathrm{eff}$, where $L_\mathrm{eff}$ is the effective lengthscale that interacts with the gravitational wave (of order the wavelength of a seismic wave of the same frequency), and $Q$ is the Moon's mechanical quality factor at that frequency.  When $QL_\mathrm{eff}\ll R_\mathrm{Moon}$, the Moon behaves inertially; when $QL_\mathrm{eff}\gg R_\mathrm{Moon}$, the Moon behaves resonantly.

The \textit{inertial regime}, in which the Moon acts like a fluid body is the traditional approach for ground based interferometric GW detectors where free test masses are used to detect the effect of gravitational waves. We will consider this in the GDC Section~\ref{ssec:GDC} below.

This section considers the \textit{mechanical regime}, in which the Moon behaves like an elastic oscillator with $QL_\mathrm{eff} \gg R_\mathrm{Moon}$.

Gravitational waves excite mechanical oscillations of the Moon, producing accelerations that induce measurable displacements of test masses. For frequencies near the Lunar normal modes, this can lead to significantly higher displacement responses. A pathway to model the resonant response is laid out in~\cite{Creighton:2025}.
The precise shape of this response curve is dependent on numerical simulations, but generally $L_\mathrm{eff}$) can be found from $10^0\,\mathrm{Hz}$ to $10^{-3}\,\mathrm{Hz}$ with the formulas below.
\begin{equation}
  \label{eq:leff}
  L_\mathrm{eff} \;\approx\; 10^3\,\mathrm{m}\left(\frac{f}{\mathrm{Hz}}\right)^{-1}\;,\qquad
  Q \;\sim\; 10^2\left(\frac{f}{\mathrm{Hz}}\right)^{-2/3}\;.
\end{equation}

A graph showing the transfer function of the inverse of the Lunar response to gravitational-wave excitation for a 1000~m L-shaped detector can be found in \cite{Creighton:2025} in Figure 2. For the 40~km, $60^\circ$ detector the response needs to be scaled by $sin(60)/40$; however, the overall structure of the transfer function remains unchanged. This response is integrated in Figure~\ref{fig:LDC_noise} in the LDC response curve in Section~\ref{ssec:LDCcombined}. In the LDC band, we assume that \emph{gravitational waves} will themselves excite seismic motions in excess of the seismic background and we treat ground motion as a potential \emph{signal} rather than a \emph{noise} source.

The LDC part of the LILA Observatory is realized through an interferometer that measures the differential length changes between the \emph{center assembly} and the \emph{far assemblies} that are 40~km away with the assemblies rigidly anchored to the lunar bedrock.
This arrangement provides direct sensitivity to length changes between the points on the lunar surface. Figure~\ref{fig:LDC} shows the optical layout of the LDC detector.
The center assemblies hold a quasi-monolithic optical bench that holds a frequency and intensity stabilized 1064~nm 500~mW laser system and the optical elements. The laser beam is passing the beam splitter and then expanded with a telescope to the beam diameter that will traverse 40~km to the far assembly.
All alignment of the beam going out to the retroreflector in the far assembly is performed on the optical bench. Using a retroreflector introduces a lateral beam shift if it is not hit in the center, but this can be fully compensated by aligning the outgoing beam. This significantly reduces the control needs of the of the retroreflector in the far assembly. Length control to keep the interferometer locked is performed on the optical bench. The state of the interferometer is read by a photodetector and recorded into a data acquisition system.
The near x and y assemblies are empty and open for the beam to pass through, but will be also rigidly anchored to the lunar bedrock.  All LDC assemblies will serve as foundations for the GDC detector.

The retroreflector behaves optically as a flat mirror and therefore requires the incident beam to be fully collimated (have a flat wavefront).  To achieve this the waist of the Gaussian beam needs to be on the far end of the interferometer. 

We require that the Rayleigh range of the beam is equal to the distance between the center and far assemblies. The Rayleigh range is given by
\begin{equation}
z_R = \frac{\pi w_0^2}{\lambda}.
\label{zR}
\end{equation}
with the wavelength $\lambda = 1064~\mathrm{nm}$ and the beam waist $w_0$.  For $z_R = 40~\mathrm{km}$ the beam waist becomes $w_0 = 11.6~\mathrm{cm}$.  Over the Rayleigh range a Gaussian beam expands by $\sqrt{2}$ so the beam on the telescope on the center assembly side has a radius of 16.5~cm.

The clipping losses of a Gaussian beam centered on a mirror are given by
\begin{equation}
L_{clip} = \exp\left(-\frac{D^2}{2w^2}\right)
\label{form:clip}
\end{equation}
with $D$ the mirror/aperture diameter and $w$ is the Gaussian beam radius.  To keep the beam on the center of the optic and minimize clipping losses we require the optic to be at least twice as large as the beam.  For these circumstances (\ref{form:clip}) provides a loss of 0.034\%.

With this requirement the retroreflectors will have to have a diameter of 47~cm and the telescope mirrors need to have an aperture of 66~cm.

\begin{figure}[thb]
\centering
\includegraphics[trim=4cm 0.5cm 4cm 0.5cm,clip,width=0.7\textwidth]{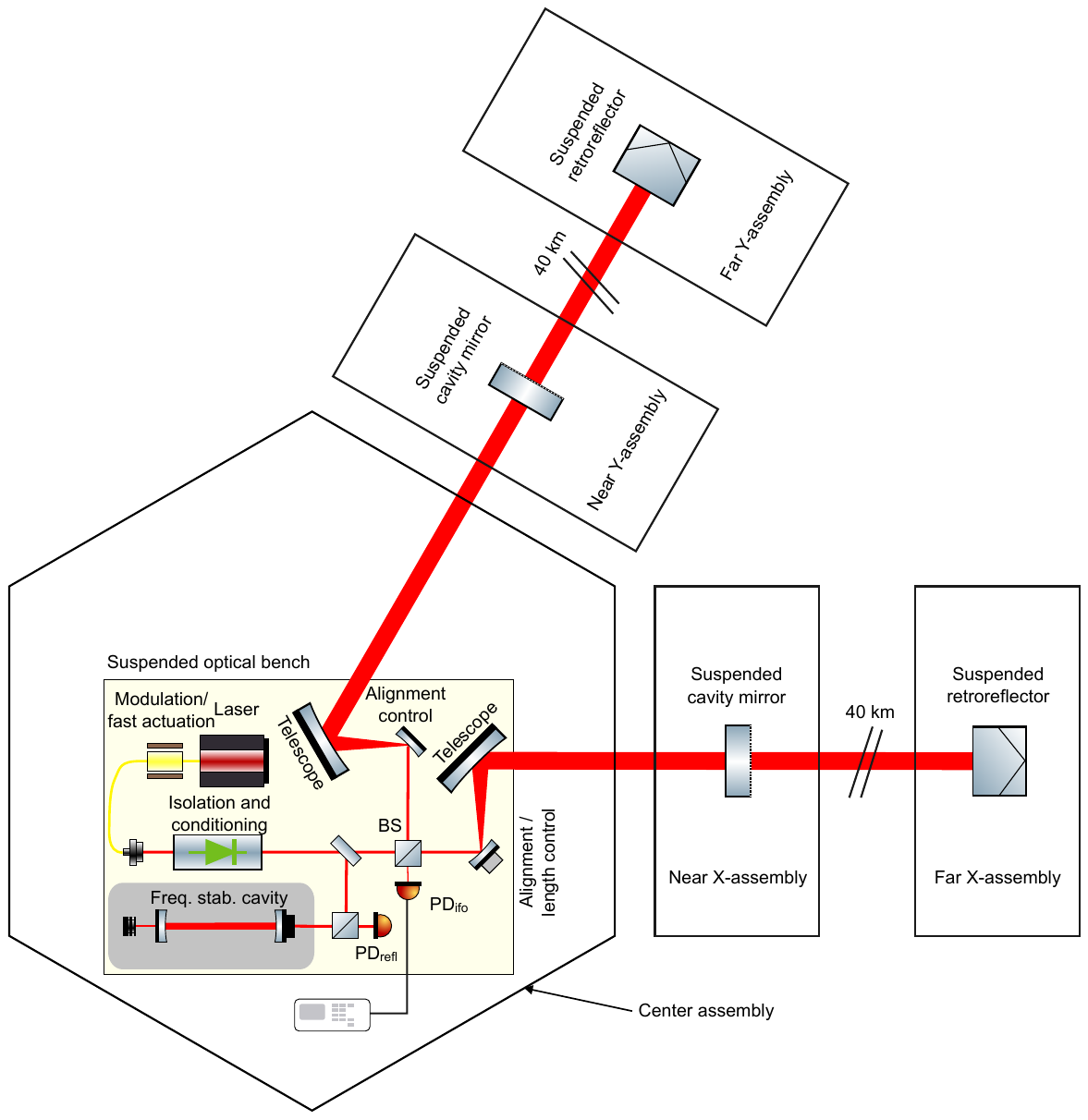}
\caption{Shows the GDC optical layout. The center assembly contains a quasi monolithic optical bench with a frequency and intensity stabilized 1064~nm 20~W laser system and the optical elements of the near side of the interferometer. The laser beam is passing the beam splitter and then expanded with a telescope to the beam diameter required to propagate through the suspended ICMs before traversing the 40~km arm to the suspended retroreflectors in the far assemblies. The ICM and the retroreflector form a Fabry-P\'erot cavity.
The state of the interferometer is read by a photodetector and recorded into a data acquisition system.}
\label{fig:GDC}
\end{figure}

\subsection{The GDC Detector}
\label{ssec:GDC}

As mentioned in the previous section, the GDC will probe the \textit{inertial regime}, in which the Moon acts like a fluid body.  This follows the approach of ground based interferometric GW detectors on Earth where suspended test masses are used to detect the effect of gravitational waves.  The GDC approach will use arm cavities as an advanced interferometric technology to increase the sensitivity of the detector~\cite{saulson1994fundamentals}. To have the detector measure the effect of GW on the mirrors that act as test masses a seismic isolation system is needed to suppress the coupling of ground motion into the detected GW signal. See Section~\ref{ssec:GDCsuspension} below for the suspension system.  Figure~\ref{fig:GDC} shows the optical layout of the GDC detector. 

The principal layout is similar, but in the near assemblies suspended input cavity mirrors (ICM) are installed. The LDC assemblies are anchored to the lunar bedrock and form a stable foundation for the GDC assemblies. The center GDC assemblies hold a suspended quasi monolithic optical bench that holds a frequency and intensity stabilized 1064~nm 20~W laser system and the optical elements.
In addition to the components that are described for the LDC layout, the GDC detector includes suspended cavity mirrors in the near assemblies that form arm cavities with the suspended retroreflectors.
The laser beam is passing the beam splitter and is then expanded with a telescope to the beam diameter that will go through the ICM and then traverse 40~km to the far assembly.

For the GDC detector the alignment of the beam going out to the retroreflector is performed on the optical bench and by actuating the ICMs. Again, all control and feedback is acting on the near side, the center and near assemblies, without the need to control the retroreflectors that are 40~km away. Length control to keep the interferometer locked is performed on the optical bench.

We target an effective cavity round-trip number of $\mathcal{N} = 15$,  corresponding to a finesse of approximately $\mathcal{F} = 94.25$, see Section~\ref{ssec:advanced_interferometry}.
The following formula shows the finesse and the dependence on the input mirror reflectivity R, assuming a 100\% reflectivity for the other mirror
\begin{equation}
\mathcal{F} = \frac{FSR}{FWHM} \approx \frac{\pi\sqrt{R}}{1-R}, 
\end{equation}
with FSR being Free Spectral Range and the FWHM the Full Width at Half Maximum.

A finesse of $\mathcal{F} = 94.25$ requires a reflectivity of 96.722\% at the input test mass mirror and the remaining absorption, clipping and scattering losses must be below 3.278\%.
Assuming the same beam parameters as in the LDC case with $w_0 = 11.6\,\mathrm{cm}$ on the retroreflectors and diameter of 47~cm and the the ICM and telescope mirrors having an aperture of 66~cm we get a clipping loss to 2 times 0.034\%. This loss is low enough to enable the targeted finesse for the arm cavities.


\subsection{GDC Suspensions}
\label{ssec:GDCsuspension}

LILA Observatory requires suspensions to realize in-band free floating test masses and to filter the residual seismic background. In \cite{Shapiro:2025} Shapiro et al.\ have investigated baseline suspension designs for LILA Observatory. We will select option 2 from that article to establish an overall GW sensitivity for the LILA Observatory detector.

\begin{figure}[htbp]
\centering
\includegraphics[width=0.3\textwidth]{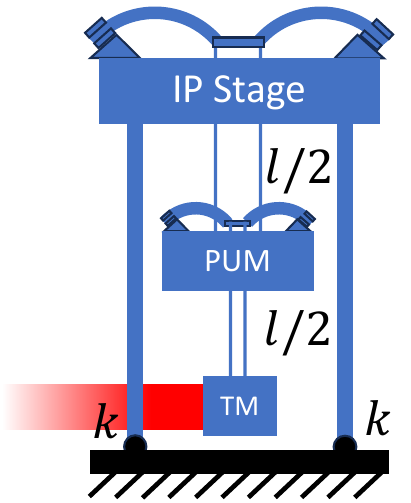}
\caption{A conceptual 3-stage suspension architecture suspending a LILA test mass (TM). It includes an inverted pendulum (IP) with geometric anti-springs. The total length is $l$, equally distributed between the lower stages. A set of anti-springs is placed at the penultimate mass (PUM).}
\label{fig:sus_2gas}
\end{figure}

The suspensions are required for the end test masses (the retro reflectors), the input test masses (the arm cavity mirrors that are on the near side) and the optical bench with beam splitter and other detector optics.  A conceptual view of the suspension is shown in Figure~\ref{fig:sus_2gas}.

The suspension parameters adopted in this study correspond to Option 2 of Table 1 in~\cite{Shapiro:2025}, but most notably we have a total length of l = 2~m, a test mass of 100~kg and a total suspension system mass of 1000~kg.

For practical purposes it is assumed in \cite{Shapiro:2025} that the seismic noise floor coupling through the suspension systems is that of the LOVBB seismometers \cite{LOVBB_2022,LOVBB_2023}, which are baselined for use in LILA at the ends of the arms and have a resolution at 1~Hz 350 times better than the Apollo sensors~\cite{LOVBB_2022}. The current best Lunar seismic measurements are from the sensors placed by the Apollo missions \cite{moonseis}, but the true background is believed to be more than an order of magnitude lower \cite{Lognonne+2009}. It is assumed that this background can be further suppressed down to the self noise level of the LOVBB seismometers~\cite{LOVBB_2022,LOVBB_2023} by either applying feedback signals to the suspension via actuation forces or by digitally subtracting those signals directly from the interferometer readout in offline postprocessing.  Subtraction up to 60 db between seismic sensors was previously shown during the InSight mission~\cite{SEIS}.

The suspension noise budget according to \cite{Shapiro:2025} for the parameters presented in this article is shown in Section~\ref{ssec:GDCcombined} in Figure~\ref{fig:GDC_noise_combined}. The graph includes the suppressed horizontal and vertical seismic noise, the thermal noise of the suspension, the coating thermal (Brownian) noise of the test mass and the radiation effects on the test mass.


\section{Noise Sources}
\label{sec:noise-sources}

The dominant fundamental noise sources for terrestrial gravitational-wave detectors typically include quantum readout noise, laser frequency noise, seismic ground motion and its coupling through suspension systems, radiation-induced noise, thermal noise in optics and coatings, Newtonian (local gravitational) noise, and technical noise. Additionally on the Moon there will be dust-induced noise.  We will consider these in
turn.

\subsection{Quantum Noise}
We investigate the limiting quantum noise sources for the LDC and GDC parts of the detector separately because the underlying interferometric detector layout is different.

\subsubsection{Strainmeter Quantum Noise}

The LDC part of the detector is based on a strainmeter where the ground motion is measured very precisely using an interferometer with the components firmly connected to the Lunar bedrock.  The quantum noise is determined by the shot noise associated with the detected light in a simple Michelson interferometer.

\begin{equation}
  \label{eq:psd-shot}
  h_{shot}(f) = \frac{1}{L\sin\zeta} \sqrt{\frac{\hbar c\lambda}{2\pi\eta P}}
\end{equation}
where $\lambda=1064\,\mathrm{nm}$ is the wavelength of the laser, $P$
is the laser power, and $\eta$ is the quantum efficiency (fraction of emitted photons detected at the photodetector), including losses along
the optical path. Figure~\ref{fig:LDC_noise} shows the strain sensitivity limited through shot noise for laser power P = 500~mW.

\subsubsection{Advanced Interferometry Quantum Noise}
\label{ssec:advanced_interferometry}
For the GDC instrument we consider a Michelson interferometer with arm cavities. This leads to the following effective quantum noise limitations for shot noise and radiation pressure noise in the low frequency limit, see~\cite{saulson1994fundamentals}:
\begin{equation}
  \label{eq:psd-sh-rp}
  h_{shot}(f) = \frac{1}{\mathcal{N} L \sin\zeta} \sqrt{\frac{\hbar c\lambda}{2\pi\eta P}} \quad ; \quad h_{rp}(f) = \frac{\mathcal{N}}{L m f^2\sin\zeta} \sqrt{\frac{2\hbar P}{\pi^3c\lambda}}
\end{equation}
where $\lambda=1064\,\mathrm{nm}$ is the wavelength of the laser, $P$
is the incident laser power, and $\eta$ is the quantum efficiency (fraction of emitted photons detected at the photodetector), including losses along
the optical path, $\mathcal{N}$ is the number of round trips in the cavity, and $m$ is the mass of the cavity mirrors. The finesse is related to the round trip number by $\mathcal{N} = \mathcal{F}/2\pi$.
The use of arm cavities allows the use of heterodyne techniques that can measure the phase response of the arm cavities while minimizing the light detected at the interferometer output by operating on the dark fringe. 
Above the arm-cavity pole frequency, the shot-noise-limited sensitivity begins to degrade.
Let us assume a factor of 15 reduction in shot noise by choosing $\mathcal{N}=15$. This is equivalent to $\mathcal{F} \approx 94.25$.

The finite storage time of the arm cavities produces an effective low-pass filtering of the shot-noise-limited strain sensitivity:
\begin{equation}
  \label{eq:storage_time}
  \tau_s = \frac{L}{c} \frac{r_1}{1-r_1} \approx \frac{L \mathcal{F}}{c \pi} = \frac{2 L \mathcal{N}}{c}
\end{equation}

Figure~\ref{fig:GDC_noise_combined} shows the strain sensitivity limited through shot noise with arm cavity pole and radiation pressure noise for $\mathcal{N}$ = 15, laser power P = 20~W, testmass mass 100~kg, wavelength $\lambda$ = 1064~nm.

\subsection{Frequency Noise}

The impact of laser frequency noise is suppressed in nearly equal-arm interferometers because frequency fluctuations primarily appear as a common-mode signal.

The required frequency noise can be estimated with
$\frac{\Delta\nu}{\nu} = \frac{\Delta L}{L}\frac{L}{L_{d0}} $, with L the arm length, $\nu$ the frequency and $L_{d0}$ the static arm length difference. With a target sensitivity $h_{target}$ the frequency requirement becomes:
\begin{equation}
    \Delta\nu = \nu\frac{\Delta L}{L}\frac{L}{L_{d0}}=\nu \, h_{target} \frac{L}{L_{d0}}
\end{equation}

Frequency noise requirements can be significantly reduced by choosing the static arm length difference to be around 40~cm. This reduces the frequency stability requirement by $10^5$.

For the LDC, we select a target sensitivity of $h_{target}  \approx 1\times10^{-21}\,\mathrm{Hz}^{-1/2}$ resulting in a  frequency noise requirement of $\Delta\nu = 2.8\times10^{-2}\mathrm{Hz}/\sqrt{\mathrm{Hz}}$.

The GDC part uses arm cavities, see Section~\ref{ssec:advanced_interferometry}, but the formula above does not consider arm cavities. The number of round trips $\mathcal{N}$ in the cavity effectively lengthens the arm length to $\mathcal{N} L$, but the static arm length difference would also lengthen to $\mathcal{N} L_{d0}$. This cancels out the $\mathcal{N}$ and the formula stays valid even with arm cavities.

For the GDC, a target strain sensitivity of $h_{target} \approx2\times10^{-23}\,\mathrm{Hz}^{-1/2}$ will be satisfied with a frequency noise requirement of $\Delta\nu = 5.6\times10^{-4}\mathrm{Hz}/\sqrt{\mathrm{Hz}}$.  Ground based GW detectors have shown that noise requirements of this level or better can be achieved and are significantly improved when further stabilization to the interferometer’s arm cavities in common-mode is performed, see~\cite{hall2016laser,cahillane2021laser}.

\subsection{Seismic Noise}

The Moon is a seismically quiet environment with a largely inactive
interior and some meteorite activity, tidal stress, meteorite impacts, and local thermal changes that can produce ground movement.
Apollo seismometers detected transient ``moonquakes'', but the continuous 
seismic background consistently remained below the noise floor of the instruments, at about $10^{-10}\mathrm{m}/\mathrm{s}^2/\sqrt{\mathrm{Hz}}$ at its peak sensitivity near 0.5 Hz \cite{Lognonne+2015b, Nunn+2020} on the vertical component and about 10 times more on the horizontal components. Meteorite impacts have been proposed as the primary source of seismic noise in the deci-herz \cite{Lognonne+2009}. With about 100 impacts detected per year with signals larger than Apollo resolution and lasting about 2 hours, this corresponds to  an Apollo noise level 2.5\% of the time. As the impact magnitude-frequency relation is about 1, this suggests therefore 25\% of the time with impact noise smaller than 1/10 of the Apollo resolution and a background seismic hum in the range of 3/100 of the Apollo resolution. 

The seismic background will remain unknown until the Farside Seismic Suite launch~\cite{aboobaker2024farside} and provides new measurements or more stringent upper limits.

Terrestrial GW detectors isolate their test masses (mirrors) from
these motions through elaborate suspension systems. For the GDC portion of the LILA Observatory we assume that the suspension system, see~\ref{ssec:GDCsuspension}, will have a seismic isolation system that is capable of suppressing the lunar seismic. See~\cite{Shapiro:2025} for the suspension design and Section~\ref{ssec:GDCcombined} shows the remaining strain noise after being filtered through the suspensions in Figure~\ref{fig:GDC_noise_combined}.

For the LDC part of the detector, the \emph{gravitational waves} themselves excite seismic motions.  Until better measurements or modeling of the seismic background are available we assume that the GW induced seismic motions are in excess of the background. We treat ground motion as a potential \emph{signal} rather than a noise source.

\subsection{Radiation Noise}

The lunar radiation environment is harsh, driven entirely by the Moon’s lack of a global intrinsic magnetic field or dense atmosphere. The environment is characterized by two primary sources and a critical secondary interaction mechanism: Galactic Cosmic Rays (GCRs) from extragalactic and galactic sources, primarily accelerated by supernova shock waves; Solar Particle Events (SEPs) from impulsive solar phenomena, including solar flares and coronal mass ejections (CMEs); Lunar albedo and secondary radiation, originating from primary GCR and SEP ions striking the lunar regolith and undergoing spallation and nuclear fragmentation reactions with target nuclei (such as oxygen, silicon, iron, and magnesium).

The radiation from the space environment creates spurious signals on the detector due to charge coupling to local bias fields, momentum transfer, and thermoelastic displacement. A detailed study is provided in~\cite{Trippe2026Radiation}. Here we use the total envelope curve for 100 mils (2.54~mm) shielding in the background environment (galactic cosmic rays and lunar albedo neutrons) as a working example.

The four principal mechanisms considered here affect only the test masses:
\begin{enumerate}[noitemsep]
\item Mean charging of the test mass leading to a coherent signal from capacitive/magnetic field coupling.
\item Stochastic single-particle charging leading to noise from similar coupling
\item Momentum transfer to the test mass from single particles
\item Thermoelastic displacement of the mirror surface from single particles
\end{enumerate}
 
Items 1-3 are acceleration noises that can couple into suspended test masses as they are used in GDC. Item 4 is a displacement effect and could also impact the LDC, but initial estimates indicate that the impact is so small that only GDC could detect it.

These 4 make up the most significant “fundamental” radiation noise effects on the GDC rather than being “technical” noise in the sense that complete mitigation is impossible or impractical. The effects are incorporated into the suspension model, see Section~\ref{ssec:GDCsuspension} and~\cite{Shapiro:2025}. The resulting strain noise effect on the suspended test masses after being filtered through the suspensions is shown in Section~\ref{ssec:GDCcombined} in Figure~\ref{fig:GDC_noise_combined}. We do not consider radiation effects on the LDC part.
 
We assume that all electronic and optic single radiation event effects can be mitigated with industry standard practices (e.g.\ voting circuits on actuators) and we do not consider them here.

\subsection{Thermal Noise}
Following~\cite{Creighton:2025}, for the LDC we need only consider Brownian thermal noise for optical surfaces along the beam path. An analysis~\cite{Harry:2009} using the fluctuation-dissipation theorem provides the power spectral density $S_x(f)$ in the position $x$ of an optical surface:
\begin{equation}
  \label{eq:psd-thermal-formula}
  S_x(f) = \frac{2k_BT(1-\sigma^2)\phi_\mathrm{eff}}{\pi^{3/2}fwY}
\end{equation}
where $k_B$ is Boltzmann's constant, $T$ is the temperature, $\sigma$
and $Y$ are the Poisson ratio and Young's modulus respectively of the
optical substrate material, $w$ is the half-width of the beam spot
(assumed Gaussian), and $\phi_\mathrm{eff}$ is the effective loss
angle of any dissipative mechanical processes.

\begin{figure}[hb]
 \centering
        \includegraphics[trim=0.5cm 2.0cm 0.5cm 1.5cm,clip,width=0.9\textwidth]{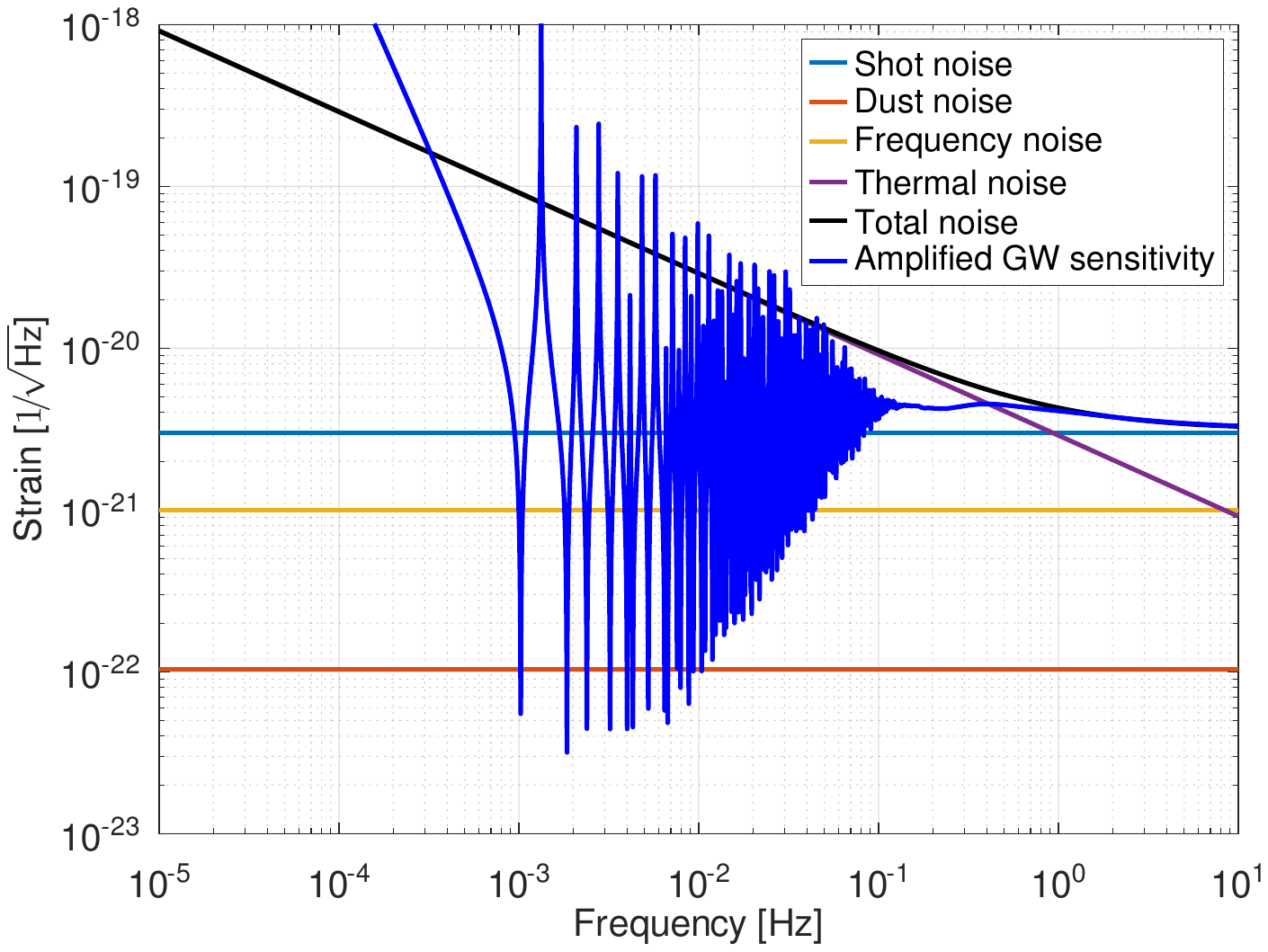}
\caption{The figure shows the LDC shot noise, dust noise, frequency noise and thermal noise limits and the resulting total strain sensitivity in the first five traces without the resonant amplification through the Moon. The sixth curve shows the expected GW strain sensitivity when the signal (lunar seismic) is amplified.}
\label{fig:LDC_noise}
\end{figure}

In the LDC strainmeter configuration, the optics and optical bench are assumed to be rigidly attached to the Lunar surface with a solid connection to the lunar bedrock. The actual coupling will need to be calculated based on the chosen detector design, component design and Brownian noise from the Moon itself using finite-element modeling. This has been done for ground based detectors~\cite{Arai:2018} and we consider a noise estimate as achievable~\cite{Creighton:2025} with the thermal noise is assumed to be:
\begin{equation}
  \label{eq:psd-thermal}
  S_x(f) = \left(1\times10^{-32}\mathrm{m}^2/\mathrm{Hz}\right)\left(\frac{T}{300\,\mathrm{K}}\right)\left(\frac{f}{\mathrm{Hz}}\right)^{\!-1}
\end{equation}
The resulting thermal noise strain is shown in Section~\ref{ssec:LDCcombined} in Figure~\ref{fig:LDC_noise}.

For GDC the thermal noise is dominated by the suspension thermal noise of the test masses that form the arm cavities and the coating thermal noise, see~\ref{ssec:GDCsuspension}. The resulting thermal noise effect on the suspended test masses is shown in Section~\ref{ssec:GDCcombined} in Figure~\ref{fig:GDC_noise_combined}.

\subsection{Newtonian Noise}

Newtonian gravitational noise from nearby moving masses is a concern for third Generation Terrestrial detectors at low frequencies.  However, the seismically-quiet environment that allows the LILA GDC to operate with a relatively simple suspension, also implies that the Newtonian noise will be less important.  The Newtonian-noise transfer function is given by Eq.~(1.8) of~\cite{Hughes:1998}, which results in a strain noise in LILA of:
\begin{equation}
    h_\mathrm{NN}(f)=\frac{4\pi G\rho}{(2\pi)^2|f^2-f_0^2|L\sin\zeta}\beta(f)X_\mathrm{ground}(f)
\end{equation}
where $\rho\approx2000\,\mathrm{kg}/\mathrm{m}^3$ is the density of Lunar rock in the vicinity of the instrument, $f_0$ is the suspension resonant frequency, $L\sin\zeta=35\times10^3\,\mathrm{m}$ is the effective arm length, and $X_\mathrm{ground}(f)=\sqrt{S_X(f)}$ is the root power spectral density of ground motion.  The parameter $\beta(f)$ is a dimensionless factor relating the ground motion to the density perturbation for a particular seismic mode or combination of modes: from~\cite{Hughes:1998} it is typically $\lesssim0.6$, but can be as high as 1.4 for certain surface modes.

\begin{figure}[hbtp]
 \centering
 \includegraphics[trim=0.5cm 2.0cm 0.5cm 1.9cm,clip,width=0.9\textwidth]{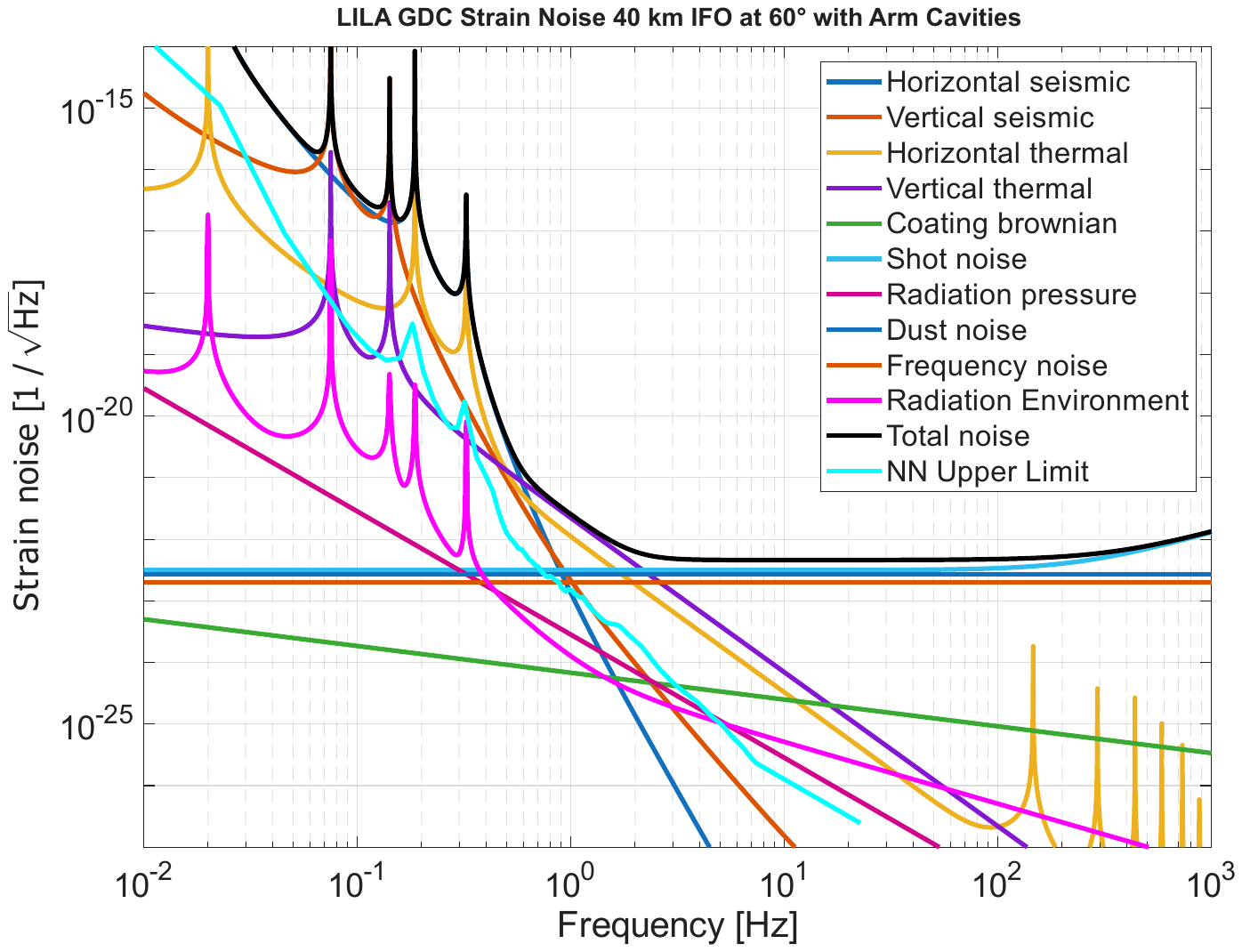}
 \caption{The figure shows the noise components as discussed in Section~\ref{ssec:GDCcombined} for the GDC related to seismic noise coupling through the suspensions, thermal noise of the suspended optics, thermal coating noise, shot noise, radiation pressure noise, dust noise, frequency noise, the radiation impact on the suspended mirrors and the resulting total strain sensitivity. The last curve shows an upper limit for the Newtonian Noise (NN) coupling to the test masses.}
\label{fig:GDC_noise_combined}
\end{figure}

On the Moon, as on Earth, we expect the seismic background at these frequencies to be dominated by \emph{surface} phenomena, such as thermal cracking~\cite{Tanimoto:2008} or micro-meteor impacts~\cite{moon_hum}.  Conservatively, then, we pick $\beta\leq1.4$ as a pessimistic upper limit.  Similarly, we take 1/10 of the Apollo seismometer noise floor from~\cite{Shapiro:2025} as the 75\% limit on $X_\mathrm{ground}(f)$. Note, however, that unlike Earth, the lunar seismic noise is known to be strongly scattered \cite{moon_hum}, which will likely substantially reduce Newtonian noise. The results are included in Figure~\ref{fig:GDC_noise_combined}, but we note that even with these pessimistic assumptions, the \emph{upper limit} Newtonian noise will not dominate the instrumental noise at any frequency.

\subsection{Limitation through Dust}
\label{ssec:dust}

Lunar dust grains can introduce random laser phase noise through Mie scattering, resulting in displacement measurement noise, see~\cite{Harris2026LunarDust,Creighton:2025,Cozzumbo:2024}.  We note that the noise power spectral density increases with the dust column density, and thus scales as the \emph{optical path length} $\mathcal{N}L$ where $\mathcal{N}$ is the number of round trips, yielding an RMS displacement noise $X\propto\sqrt{\mathcal{N}L}$ and a strain noise $h=X/(\mathcal{N}L\sin\zeta)$.  From Equation~(5) in~\cite{Creighton:2025} (with some changes in notation) follows for the strain:
\begin{equation}
    h_\mathrm{dust}=\mbox{$\frac{4}{3}$}\pi\left\langle a^3\right\rangle\frac{n^2-1}{\sin\zeta}\sqrt{\frac{\rho_N}{wv\mathcal{N}L}}
\end{equation}
where $n\approx1.5$ is the index of refraction of dust grains, $a$ is the grain diameter, $\rho_N$ is the number density of grains, $v$ is the typical grain velocity, and $w$ is the width of the beam.

Using the values $\rho_N\sim3\times10^{-3}\mathrm{m}^{-3}$, $\langle a^3\rangle^{-1/3}\sim0.7\,\upmu\mathrm{m}$, $v\sim300\,\mathrm{m}/\mathrm{s}$ from~\cite{Creighton:2025}, and taking $w=0.1\,\mathrm{m}$ and $\mathcal{N}=15$, we find
\begin{equation}
h_\mathrm{dust}\approx2.7\times10^{-23}\,\mathrm{Hz}^{-1/2}
\end{equation}
However there is good reason to think that these are pessimistic estimates.  The LADEE mission~\cite{Horanyi:2015} observed a highly asymmetric dust cloud around the Moon, with high levels of dust on the day side and especially the terminator, and much lower levels on the night side.  This diurnal variation is consistent with grains charged by Solar ionizing radiation and levitated in the Moon's electrostatic field~\cite{zongye2024simulations_dust}, with a lesser contribution from ballistic dust grains launched by micro-meteoroid impacts.  During the Lunar night, $\rho_N$ can be an order of magnitude lower: $\lesssim0.5\times10^{-3}\mathrm{m}^{-3}$.  If these grains are ballistic, they will likely have higher velocities, comparable to Lunar escape speed: $v\sim1\,\mathrm{km}/\mathrm{s}$.  Without the levitating fields, grain sizes might also be smaller ($\lesssim0.4\,\upmu\mathrm{m}$), though the LADEE data is too ``coarse-grained'' to resolve this.  With these more optimistic numbers, the dust noise level could plausibly be as low as:
\begin{equation}
h_\mathrm{dust}\approx1\times10^{-24}\,\mathrm{Hz}^{-1/2} \makebox[0pt][l]{\qquad(nighttime)}
\end{equation}

An exact forward Mie scattering analysis was performed in Harris et al.~\cite{Harris2026LunarDust} at a wavelength of 1064~nm with an LDEX grain size distribution and a size dependent particle velocity model. For the assumed particle population and velocity distribution, the modeled scattering noise peaks near a grain radius of 0.40~µm. Accounting for size dependent velocities reduces the integrated scattering noise power to approximately 45\% of the constant velocity result. That extrapolated dust population model gives a strain sensitivity prediction that is about a factor of 10 lower than the numbers presented above. These results are sensitive to the dust distribution and particle velocity assumptions. The reduction relative to the constant velocity model suggests that these assumptions may overestimate the scattering noise for the modeled dust population. Realistic lunar dust conditions could make lower noise levels plausible.

Ultimately we must wait for more comprehensive empirical data to better model the contributions of Lunar dust.

\subsection{Other Noise}
\label{ssec:other-noise}

``Technical noise'' refers to various measurement errors and perturbations introduced by feedback and control loops, electronic and computational artifacts, etc.  For purposes of this analysis we will treat these as solvable problems rather than irreducible noise.

\subsection{Combined LDC noise curve}
\label{ssec:LDCcombined}

Figure~\ref{fig:LDC_noise} presents the combined LDC strain noise curve with all applicable noise contributions to the LDC detector, as covered in this section above, in one combined plot. The individual noise contributions include shot noise, dust-induced noise, frequency noise, and thermal noise, together with the resulting total strain-noise curve. The last curve shown is the GW strain sensitivity when the Moon acts as a resonant bar and amplifies the GW signal effectively increasing the GW detector sensitivity.

\subsection{Combined GDC noise curve}
\label{ssec:GDCcombined}

Figure~\ref{fig:GDC_noise_combined} summarizes the relevant noise sources discussed in this section for the GDC component of the detector. The individual noise limits for horizontal and vertical seismic coupling, horizontal and vertical suspension thermal noise coupling, coating thermal noise, radiation induced noise, shot noise, dust noise, frequency noise and the total combined noise limit are shown. The last curve shows an upper limit for the Newtonian Noise coupling to the test masses.


\begin{figure}[!ht]
\centering
\includegraphics[width=0.8\textwidth]{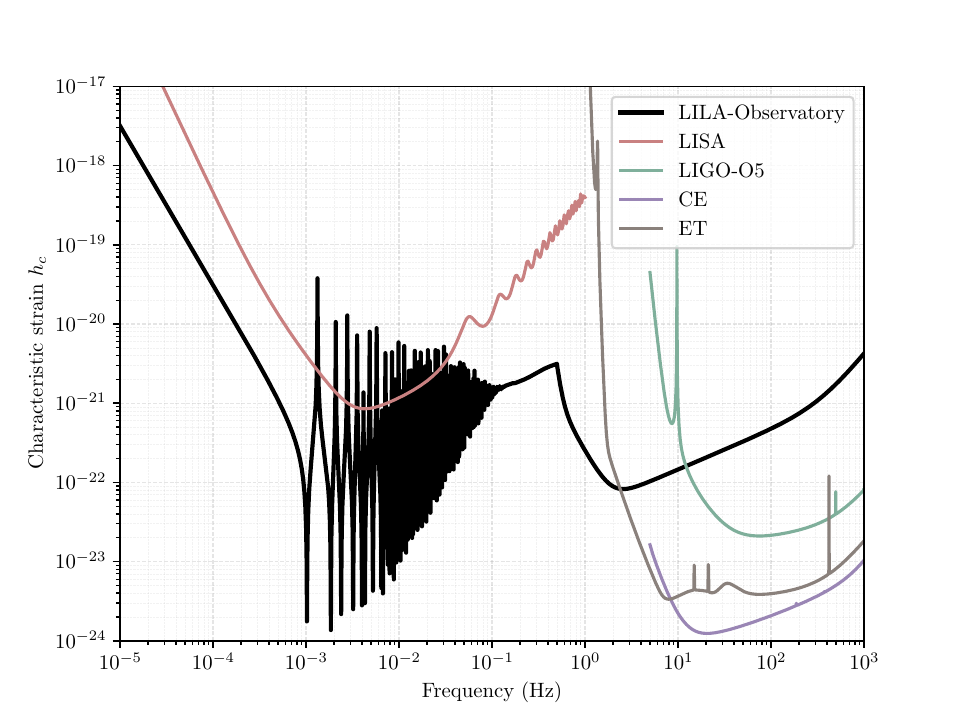}
\caption{Characteristic strain sensitivity of the full LILA Observatory along with other current and planned gravitational-wave detectors.}
\label{fig:LILA_obs_char_sensitivity}
\end{figure}

\section{Astrophysical Reach}
\label{sec:astrophys}

This section investigates the achievable horizon distances as a function of their mass using the gravitational-wave sensitivity curves for the LDC and GDC detectors presented in Section \ref{sec:noise-sources}.





\subsection{Characteristic Strain Sensitivity}

Figure~\ref{fig:LILA_obs_char_sensitivity} shows the characteristic strain sensitivities of various second-generation, third-generation, and lunar gravitational-wave detectors as a function of frequency.

\subsection{Horizon distance}

As a metric of detector performance, we calculate the horizon distances, which informs one of how far in the Universe can a certain binary system be observed provided it has accumulated a signal-to-noise ratio (SNR) of 8. We compute this for equal-mass systems and assume the binary to be located at an optimal sky location with an optimal orientation (inclination=0), using the waveform model IMRPhenomD.

\begin{figure}[!hb]
    \centering
    \includegraphics[width=0.7\linewidth]{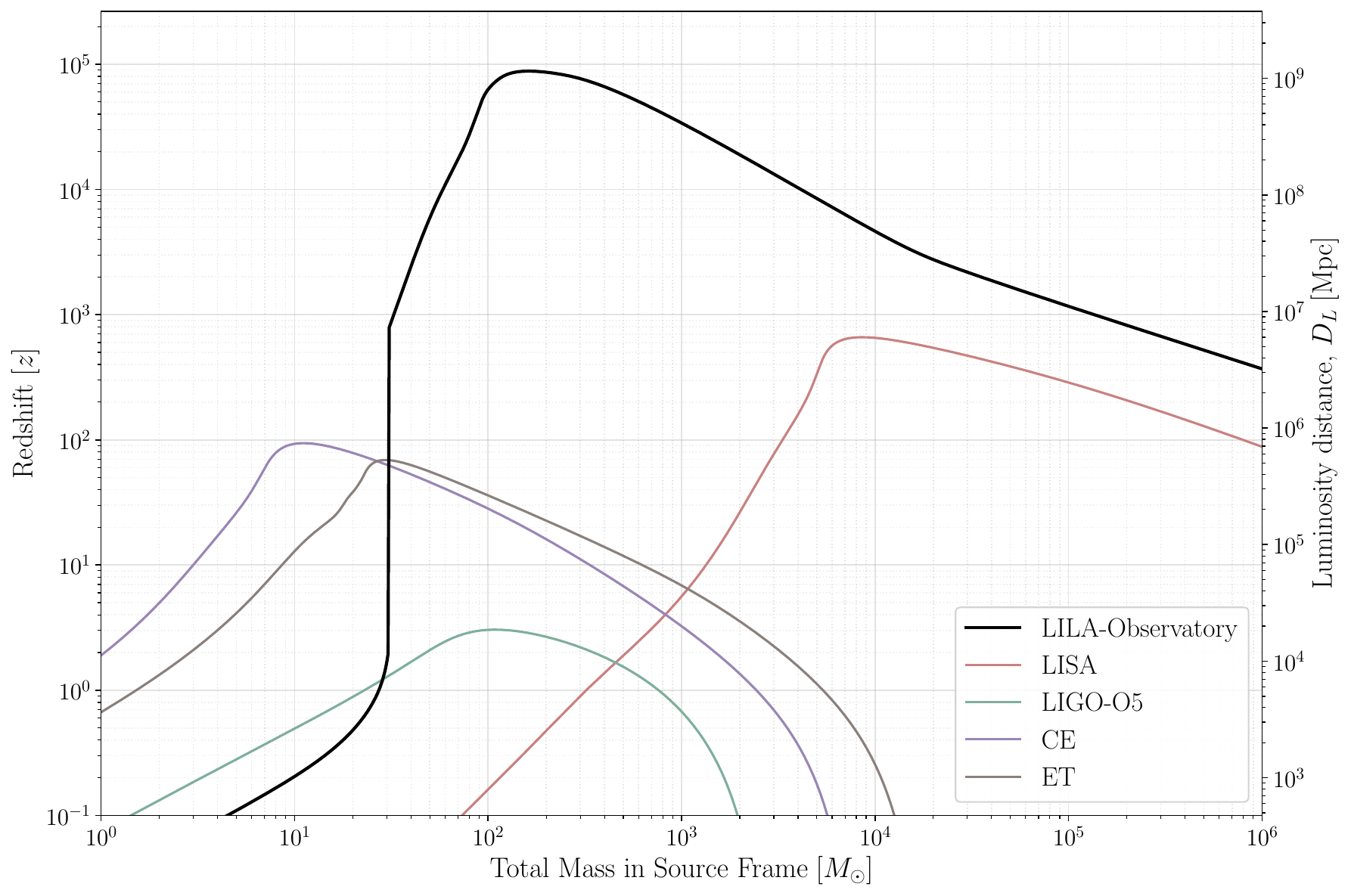}
    \caption{Horizon distance curves  for an SNR
detection threshold of $\rho$=8.}
    \label{fig:Dl_horizon}
\end{figure}

Figure~\ref{fig:Dl_horizon} shows this horizon distance and corresponding redshift as a function of the source-frame binary total mass. We see that LILA Observatory outperforms LISA for higher-mass binary black hole systems ($\gtrsim$ 100$M_{\odot}$). For this result, we assume a 10 year mission lifetime for LISA and LILA. 


\section{Conclusions}
\label{sec:conclusions}

In this paper, we have presented a concept for the LILA Observatory mission, including its fundamental design parameters and corresponding sensitivity estimates for a lunar gravitational-wave detector based on both unsuspended laser strainmeters and a suspended advanced interferometer configuration with arm cavities. The proposed system leverages established technologies that have already been developed and demonstrated for terrestrial gravitational-wave observatories and other space-based missions.

As shown in Figure~\ref{fig:LILA_obs_char_sensitivity}, the projected sensitivity of the LILA Observatory is competitive with that of orbital gravitational-wave detectors in the millihertz frequency band while simultaneously opening an important observational window in the decihertz regime, below the frequency range accessible to terrestrial detectors.

The LILA Observatory has the potential to address a broad range of key scientific objectives, from long-duration observations of stellar-mass, intermediate-mass, and supermassive compact binary systems to investigations of primordial gravitational-wave backgrounds from the early Universe. By exploiting the unique environmental advantages of the Moon, the observatory offers promising opportunities to deepen our understanding of fundamental physics and the evolution of the Universe.



\ack{T.C. and V.Q. were supported by a sub-award from the National Aeronautics and Space Administration grant (80NSSC26K0496). M.P.P. was supported by funds from the Jet Propulsion Laboratory, California Institute of Technology, under a contract with the National Aeronautics and Space Administration (80NM0018D0004). P.H., J.T., and K.J. acknowledge the support of NASA grant 80NSSC26K0496 and from the Vanderbilt Lunar Labs Initiative, which is supported in part by the John Templeton Foundation. J.T. and K.J. acknowledge the support from the Vanderbilt University Office of Vice-Provost for Research and Innovation. K.J. acknowledges the support of the National Science Foundation CAREER award AST-2544531. P.L. acknowledges the support of CNES and of the Crossing Cutting Edge program of Université Paris Cité (ANR-21-EXES-0002).  B.S. acknowledges support from the Space Formulation Mission Area at the Johns Hopkins Applied Physics Laboratory.}

\bibliography{lilanoise}

\end{document}